\documentclass[aps,prapplied,reprint,twocolumn]{revtex4-2}
\usepackage{amssymb}
\usepackage{graphicx}
\usepackage{amsmath}
\usepackage{epsfig}
\usepackage{array}
\usepackage{multirow}
\usepackage{color}
\usepackage{esint}
\usepackage{bm}
\usepackage{bbm}
\usepackage{epstopdf}
\usepackage{mathtools}
\usepackage{soul}
\usepackage[dvipsnames]{xcolor}
\usepackage{tikz}
\usepackage{tabularx}

\usepackage[bookmarks=true,pdftex,colorlinks=true,urlcolor=blue,linkcolor=black,citecolor=blue,breaklinks=true,hypertexnames=false]{hyperref}
\usepackage{physics}
\usepackage{makecell}
\usepackage{booktabs}

\begin{document}

\title{Fast and efficient algorithm for scalable atomic rearrangement using lightweight convolutional neural networks}

\author{Jingjie Zhou}
\affiliation{State Key Laboratory for Mesoscopic Physics and Frontiers Science Center for Nano-optoelectronics, School of Physics, Peking University, Beijing 100871, China}

\author{Zihheng Liang}
\affiliation{State Key Laboratory for Mesoscopic Physics and Frontiers Science Center for Nano-optoelectronics, School of Physics, Peking University, Beijing 100871, China}

\author{Bo Song}
\email{bsong@pku.edu.cn}
\affiliation{State Key Laboratory for Mesoscopic Physics and Frontiers Science Center for Nano-optoelectronics, School of Physics, Peking University, Beijing 100871, China}

\begin{abstract}

Atomic rearrangement is crucial for scaling up neutral-atom arrays for quantum computing and simulation. Notably, recently proposed implementations of Shor's algorithm require tens of thousands of reconfigurable qubits. However, path optimization and its computational cost remain challenging in scaling up atom arrays. Here, we develop an atomic rearrangement algorithm based on a convolutional neural network (CNN) initially trained on data generated using breadth-first search (BFS), and benchmark its performance for both acousto-optic deflectors (AODs) and spatial light modulators (SLMs). Our algorithm generates fast rearrangement paths while efficiently reducing computational overhead, with planning times of 20$\,$ms for AOD transport and 2.5$\,$ms for SLM transport for a 10,000 atom array with a 90$\%$ filling fraction. Furthermore, we demonstrate the generality of our algorithm by applying it to different geometries and filling fractions. Our method paves the way for efficient manipulation of large-scale atom arrays.

\end{abstract}

\maketitle

\section{Introduction}

Neutral atoms have emerged as a promising platform for quantum computing and quantum simulation, benefiting from scalability, high controllability and flexible geometries~\cite{browaeys2020many,kaufman2021quantum,gross2017quantum}.
Fast and efficient preparation of defect-free atomic configurations is a crucial step for these applications. However, atomic arrangement optimization and its computational cost hinder the scalability of large atom arrays.

Recent experiments have demonstrated tweezer arrays containing approximately $10^4$ atomic qubits~\cite{Manetsch2025,wang2026trapping}, while theoretical estimates show that the practical implementation of Shor's algorithm requires $10^4$--$10^6$ reconfigurable atomic qubits~\cite{Cain2026}.
Despite advances in atom-rearrangement strategies ranging from matching-based assignment to parallel line-wise moves~\cite{barredo2016atom,endres2016atom,lee2017defect,kim2019gerchberg,schymik2020enhanced,sheng2021efficient,tian2023parallel,wang2023accelerating,lin2024ai,knottnerus2025slm,engel2026omnidirectional,zhang2026assembling}, efficient rearrangement at extremely large scales remains challenging in terms of both optimization quality and computational cost. Meanwhile, machine learning has emerged as a powerful tool for quantum physics~\cite{carleo2019physical}, and has also been applied to atom rearrangement using spatial light modulators (SLMs)~\cite{lin2024ai,zhang2026assembling}.

Here, we develop a lightweight convolutional neural network (CNN) for two rearrangement approaches, acousto-optic deflectors (AODs) and SLMs. The network is initially trained on data generated using breadth-first search (BFS).
For a $100\times100$ target array at a
90\% filling fraction, our algorithm generates a complete AOD-based rearrangement path in approximately $20\,$ms and an SLM-based rearrangement path in around $2.5\,$ms. It reduces the number of AOD line operations by 70\% and the maximum SLM displacement by up to 10\% compared with the Hungarian algorithm. Moreover, our algorithm maintains high performance across a range of array sizes, geometries and initial loading fractions.

\begin{figure*}[!t]
    \centering
    \includegraphics[width=1\linewidth]{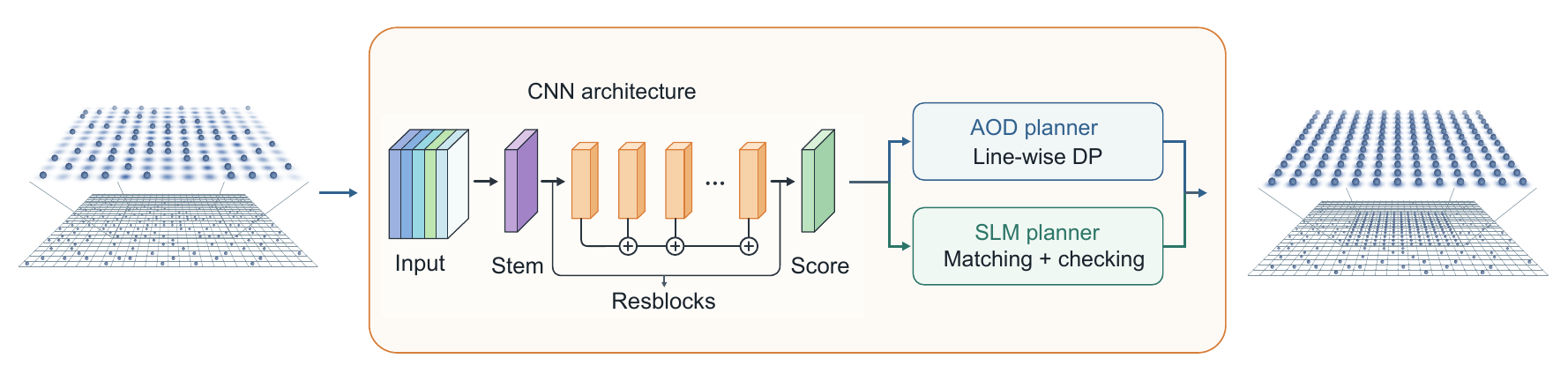}
    \caption{
    \textbf{Architecture of the atomic rearrangement algorithm.}
    The occupation and target pattern are encoded as input and processed by a CNN consisting of a convolutional stem and residual blocks. The network produces site-wise motion scores that guide two transport planners for AOD and SLM. The AOD planner selects collective line moves using dynamic programming, whereas the SLM planner performs target matching followed by continuous clearance checks. The resulting plans transform the stochastically loaded array into the target configuration. See Appendix~\ref{sec:sm_arch} for layer details.}
    \label{fig:Architecture}
\end{figure*}

\section{Atomic rearrangement}

We develop transport models for AOD- and SLM-based atomic rearrangement to account for their different motion constraints. AODs offer rapid response rates on the order of $100\,$kHz to MHz, but restrict atomic motion to collective transport along rows and columns. In contrast, SLMs provide greater flexibility in parallel transport along arbitrary two-dimensional (2D) trajectories, albeit with slower refresh rates, typically on the order of $10\,$Hz to kHz.

\textit{AOD-based rearrangement}. A pair of orthogonal (dual-axis) AODs driven by multiple radio-frequency (RF) tones generates 2D optical tweezers.
Because each RF tone addresses an entire row or column, all tweezers along each line can move collectively at high speed. The frame rate is limited by the spot size on the AODs. At each operation step, the algorithm selects a row or column to change. We define these simultaneous line-wise movements as a single step. This restricted action space is compatible with the experimental transport constraints while reducing the dimensionality of the rearrangement problem.

\textit{SLM-based rearrangement}. SLM-generated mobile tweezer arrays can operate in either the Fourier or image plane, enabling arbitrary 2D transport of individual tweezers in any direction. 
This favors parallel rearrangement, in which all assigned atoms can be transported simultaneously.
Accordingly, each target site $\bm t_i$ is assigned a different initially occupied site $\bm o_i$.
The target array has a slightly larger spacing between atoms~\cite{zhang2026assembling,lin2024ai}.
The assigned atoms move synchronously along straight lines,
$\bm r_i(\eta)=\bm o_i+\eta(\bm t_i-\bm o_i)$, 
with $0\le \eta\le1$.
At equal $\eta$, every pair of assigned atoms should remain separated by at least 0.7 times the initial array spacing to avoid collisions~\cite{lee2017defect}, and this clearance is evaluated continuously over $\eta$.
Since all atoms can be transported simultaneously, the maximum displacement among all atoms determines the required transport distance and thus the number of movement steps.

More recently, spatial light modulators based on electro-optic modulators (EOMs) have emerged as a new approach to generating mobile optical tweezers~\cite{bytyqi2026device,wei202610,deters2026ultrafast}. By mapping optical frequencies to 2D tweezer positions, they enable simultaneous and independent control of individual tweezers via frequency addressing. Our rearrangement algorithm is also applicable to these EOM-based SLMs.

\section{Architecture}
Figure~\ref{fig:Architecture} shows our architecture based on a lightweight convolutional neural network.
The array configuration is encoded into five spatial maps: occupation $O$, target $T$, occupied target sites $OT$, target holes $T(1-O)$, and surplus atoms $O(1-T)$. These maps formulate rearrangement as defect repair using atoms from the surrounding reservoir; see Appendix~\ref{sec:sm_arch} for details.
A lightweight 2,625-parameter fully convolutional backbone operates on average-pooled inputs and bilinearly interpolates its five output fields back to the initial array.
Coarse-graining captures broad spatial context at low computational cost, while translationally shared filters allow the network to handle arbitrary array sizes. 
We generate training trajectories on small arrays, where exact BFS remains computationally tractable, and evaluate the resulting models on larger arrays. The AOD-based model is fine-tuned using the reference field derived from the target geometry and optimization of the output layer to achieve fewer steps, whereas the SLM-based model is fine-tuned using 2D matching supervision.

In both rearrangement methods, the CNN predicts site-wise scores for staying and moving in four directions.
In the AOD-based rearrangement, the interpolated directional scores are evaluated once on the initial configuration and combined with immediate target-coverage and hole-proximity gains. Then the exact one-dimensional dynamic programming selects valid collective line moves, with deterministic residual repair closing the final defects.
For each SLM target $\bm t$, we consider occupied sources within a radius of 2.25.
We retain up to five sources with the lowest ranking cost
$c(\bm o,\bm t)=\alpha\|\bm t -\bm o\|^2-f_0(\bm o)-\bm v(\bm o)\cdot(\bm t -\bm o)$, where $\alpha=2.86$ is selected on a validation set and fixed throughout, $f_0(\bm o)$ is the stay score and $\bm v(\bm o)=(f_{\rm down}-f_{\rm up},f_{\rm right}-f_{\rm left})$ is the directional score in row--column coordinates.
The decoder first finds the smallest distance cutoff that permits a complete matching in the retained bipartite graph.
It then runs a Euclidean-cost auction within this cutoff and checks continuous clearance along all resulting paths.

\section{Performance and efficiency benchmarks}

We compare the performance of our model with that of conventional algorithms. The results show that our model achieves higher rearrangement efficiency and shorter computation times, demonstrating its advantages over the conventional algorithms in both AOD- and SLM-based arrangement.

\subsection{AOD-based rearrangement}

For AOD transport, we assess efficiency through two metrics: the number of line operations required to fill the target $n_{\rm step}$ and the computational time needed to generate the complete path $t_{\rm run}$.
All methods use the same initial configurations, target masks, and unit-displacement line rule.

\begin{figure}[tbp]
    \centering
    \includegraphics[width=0.9\columnwidth]{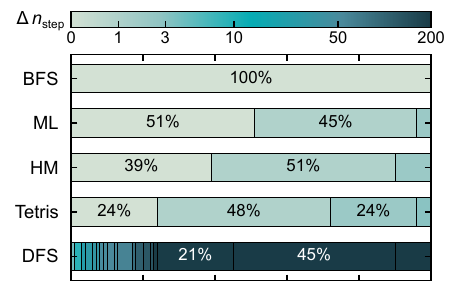}
    \caption{\textbf{Benchmark of different AOD-based rearrangement algorithms.} We benchmark breadth-first search (BFS), depth-first search (DFS), Tetris adapted to our rules, Hungarian matching (HM), and the proposed machine-learning (ML) planner. The ML planner achieves the optimum in half of the instances and requires only one more operation in most of the remaining cases.
    All methods are evaluated on the same 100 uniformly loaded $5\times5$ configurations, each with 18 atoms and a central $3\times3$ square target.
    The excess step count is $\Delta n_{\rm step}=n_{\mathrm{step}}-n_0$, where $n_0$ is the optimal solution step calculated by BFS.}
    \label{fig:efficiency}
\end{figure}

We evaluate solution quality on $5\times5$ instances over 100 repetitions, each containing 18 atoms and a central $3\times3$ square target.
Our AOD planner averages $n_{\rm step}=2.5$ line operations, compared with 2.7 for Hungarian matching (HM), 3.1 for Tetris~\cite{wang2023accelerating}, and 2.0 for exact BFS in Fig.~\ref{fig:efficiency}.
The planner reaches the optimum in 51\% of cases and is within one operation of it in 96\% of cases.
As the system size increases, the rapidly growing search space makes BFS prohibitively expensive in both time and memory.
For HM, we convert the assignments returned by the Hungarian algorithm into valid line operations under the same AOD transport rule.

\begin{figure}[!th]
    \centering
    \includegraphics[width=0.9\columnwidth]{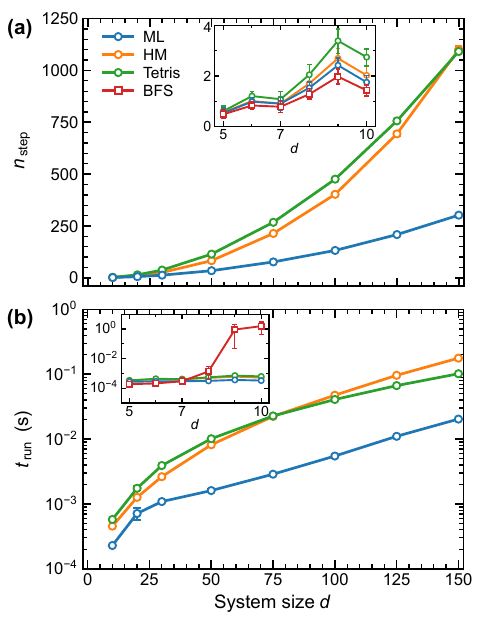}
    \caption{
    \textbf{AOD-based rearrangement performance and efficiency.} \textbf{(a,b)} are the average step of line operation $n_{\mathrm{step}}$ and the planning time $t_{\mathrm{run}}$ as a function of system size $d$, respectively. Each size includes 20 uniform and 20 Gaussian configurations, each containing $\lfloor0.9d^2\rfloor$ atoms and a central $\lfloor2d/3\rfloor\times\lfloor2d/3\rfloor$ target. Our ML algorithm achieves performance comparable to BFS while substantially reducing computational time.}

    \label{fig:benchmark_runtime}
\end{figure}

\begin{figure*}[!t]
    \centering
    \includegraphics[width=\textwidth]{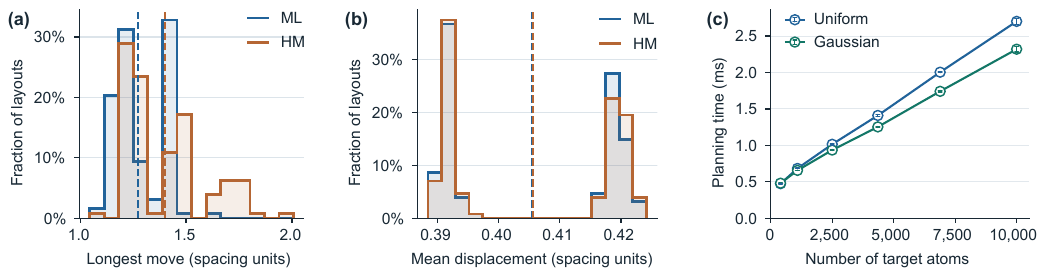}
    \caption{\textbf{SLM-based rearrangement performance.} \textbf{(a, b)} Distributions of the longest and mean displacements per layout for the proposed planner and global Hungarian assignment, using the same 64 uniform and 64 Gaussian layouts with 10,000 target atoms.
    Histograms are normalized separately for each method, and dashed lines indicate the corresponding means. Distances are given in units of the initial array spacing. \textbf{(c)} The GPU-assisted planning time versus the number of target atoms for uniform and Gaussian loading. Error bars indicate 95\% bootstrap intervals. The benchmark is performed at an initial filling fraction of $90\%$.
}
\label{fig:slm_results}
\end{figure*}

We benchmark against exact BFS on small arrays and against Tetris and Hungarian matching across different array sizes. The coarse-grained policy is initialized using BFS trajectories on $7\times7$ arrays and then trained at $d=100$ and $150$.
The resulting planner is evaluated with fixed weights and planner settings. This size flexibility arises from the fully convolutional architecture, which accepts inputs with variable spatial dimensions.
Figure~\ref{fig:benchmark_runtime} shows benchmarks at a 90\% filling fraction for both uniform and Gaussian loading configurations. We perform three independent timing measurements for each configuration and plot the mean of the median values across configurations.

Our planner uses fewer operations on average than HM and Tetris at every tested size. At small arrays $d=10$, our planner remains close to the BFS optimum: it requires $n_{\rm step}=1.75$ operations versus 1.43 for BFS, while reducing the planning time from $1.57\,$s to $0.33\,$ms.
For the large $150\times 150$ array, our planner requires $n_{\rm step}=302$ operations and a planning time of $t_{\rm run}=20.4\,$ms, compared with 1091 operations and $101.9\,$ms for Tetris, and 1101 operations and $177.3\,$ms for HM.
At fixed network width and depth, the computational cost of our algorithm scales linearly with the number of sites, while the total planning cost also depends on the trajectory length and the number of line-wise updates. See Appendix~\ref{sec:sm_train} for the detailed training procedure and benchmark protocols.

\subsection{SLM-based rearrangement}

The shared architecture extends directly to SLM transport.
The SLM-based rearrangement is fine-tuned on 2D matching solutions and is then deployed with the ranking cost $c(\bm o,\bm t)$; see Appendices for details.
We evaluate six arrays from $30\times30$ to $150\times150$. Each array contains $\lfloor0.9d^2\rfloor$ atoms and a centered square target of side $\lfloor2d/3\rfloor$ with a spacing of 1.25 in units of the initial array spacing.
Each size includes 20 uniform and 20 Gaussian layouts, increased to 128 per distribution at $d=150$.
The CNN and candidate ranking run on an RTX 4090 GPU, while assignment decoding and clearance checks use one CPU core.
All layouts yield complete plans and satisfy the 0.7 minimum-separation constraint.

The planning time grows almost linearly with the number of target atoms in Fig.~\ref{fig:slm_results}(c).
For the $100\times100$ target, the planner averages $2.7\,$ms on uniform layouts and $2.3\,$ms on Gaussian layouts.
As a baseline, we compute a global Hungarian assignment with squared Euclidean cost on the first 64 layouts per distribution at $d=150$. All 128 baseline plans pass the same clearance check.
On these layouts, the mean planning times are $2.8\,$ms and $2.5\,$ms for our planner, compared with $1.46\,$s and $1.44\,$s for the global Hungarian baseline.
This speedup is enabled by the sparse candidate graph, which contains at most 50,000 source--target edges, compared with 202.5 million entries in the dense cost matrix.

The planner also reduces the average longest displacement by 8\% for uniform loading and by 10\% for Gaussian loading relative to the global Hungarian assignment, as shown in Fig.~\ref{fig:slm_results}(a).
Meanwhile, the mean displacements differ from the global Hungarian baseline by less than 0.08\% for both loading distributions, as shown in Fig.~\ref{fig:slm_results}(b).
The planner reduces the longest displacement with negligible loss of transport optimality. Its computational cost is substantially lower than that of the global Hungarian assignment.

\section{Generalization}

We evaluate the generalization of our framework across different target geometries and initial filling fractions. We first examine geometric generalization using a $5\times5$ tweezer array. 
In this setting, 18 initially loaded atoms are rearranged to fill nine target sites forming different geometries.
The same 100 initial configurations are used for each target, and the trained weights and planner settings are kept fixed.
The triangular patterns test generalization to previously unseen target geometries.

\begin{figure}[bp]
    \centering
    \includegraphics[width=\columnwidth]{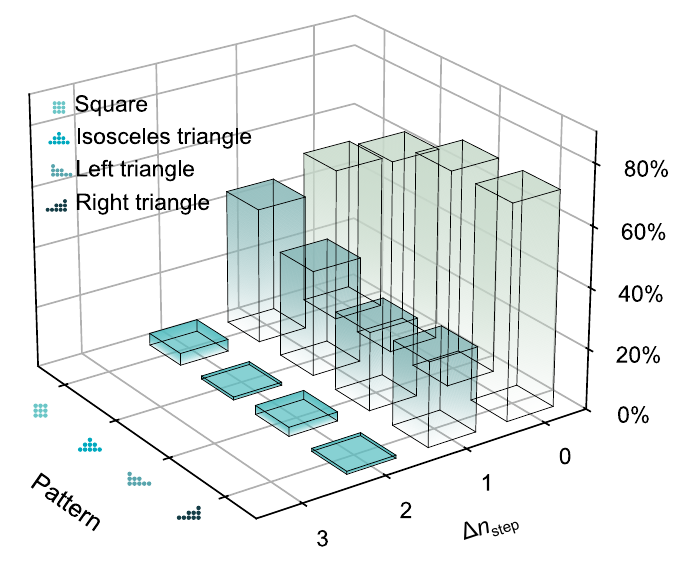}
    \caption{
    \textbf{Generalization across different target geometries.}
    The same 100 uniformly loaded $5\times5$ initial configurations, each containing 18 atoms, are used for four nine-atom target patterns: a square, an isosceles triangle, and left- and right-oriented right triangles.
    All evaluations use fixed model weights and planner settings.
    For each target geometry, the bars show the distribution of the excess step count $\Delta n_\mathrm{step}=n_{\mathrm{step}}-n_0$, where $n_0$ is the optimal solution calculated by BFS. Our algorithm achieves near-optimal performance across different target geometries.}
\label{fig:Generalization}
\end{figure}

Figure~\ref{fig:Generalization} shows that our algorithm achieves performance close to the BFS optimum, as quantified by the excess step count $\Delta n_{\rm step}$.
Several representative target geometries are considered, including a square, an isosceles triangle, a left-oriented right triangle, and a right-oriented right triangle.
The mean excess is 0.53 operations for the square, 0.37 for the isosceles triangle, 0.32 for the left triangle, and 0.30 for the right triangle.
The fraction of solutions within one operation of the optimum ranges from 96\% to 99\% across shapes, while all solutions are within two operations.

Finally, we evaluate our AOD-based algorithm at 50\%, 70\%, and 90\% initial loading on a $44\times44$ array with a central $30\times30$ target using loading-specific weights.
The results on 40 uniform random configurations per loading level are summarized in Table~\ref{tab:loading_benchmark}.
Across all three loading fractions, our planner achieves the fewest line operations and the shortest planning time.

\begin{table}[htbp]
    \caption{Benchmark of AOD-based rearrangement at different initial filling fractions.}
    \label{tab:loading_benchmark}
    \begin{ruledtabular}
    \begin{tabular}{clrrr}
        Metric & Loading & ML & HM & Tetris \\
        \hline
        \multirow[c]{3}{*}{$n_{\mathrm{step}}$}
        & 50\% & 548 & 2,334 & 626 \\
        & 70\% & 182 &   702 & 331 \\
        & 90\% & 52  &   128 & 134
        \\[5pt]
        \multirow[c]{3}{*}{$t_{\mathrm{run}}$ (ms)}
        & 50\% & 5.8 & 165.9 & 39.7 \\
        & 70\% & 3.5 &  54.0 & 22.5 \\
        & 90\% & 2.0 &  11.7 & 10.9 \\
    \end{tabular}
    \end{ruledtabular}
\end{table}

These results demonstrate that the framework generalizes across target geometries, array sizes and initial filling fractions while maintaining high solution quality and practical computation times for large-scale atom rearrangement.

\section{Conclusion}

We have developed a computationally efficient rearrangement algorithm based on a convolutional neural network for the fast preparation of large-scale defect-free neutral-atom arrays. We demonstrated exact line-wise dynamic programming for AOD-based rearrangement and sparse assignment with continuous clearance checks for SLM-based rearrangement. For AOD, our algorithm reduces average line operations by more than $70\%$ and generates plans in approximately $20\,$ms. For SLM, it plans a $100\times100$ target in $2.5\,$ms and shortens the longest move relative to the Hungarian algorithm. We further demonstrate strong generalization of our approach across different target geometries and initial filling fractions.
Motivated by recent experiments showing about $10^4$ atomic qubits and proposed implementations of Shor's algorithm~\cite{Manetsch2025,wang2026trapping,Cain2026}, 
our scalable rearrangement approach could facilitate dynamic geometry control in quantum simulation, qubit routing, and quantum error correction.

\section*{Acknowledgments} 

This work was supported by the Quantum Science and Technology-National Science and Technology Major Project (2024ZD0301800), the Beijing Natural Science Foundation (Z240007), the National Natural Science Foundation of China (12374242), the Scientific Research Innovation Capability Support Project for Young Faculty (ZY2025014) and SRAFS.

\section*{Data Availability}

The data presented in this work are available on the Peking University Open Research Data Platform.

\appendix
\counterwithout*{equation}{section}
\setcounter{equation}{0}
\renewcommand{\theequation}{A\arabic{equation}}

\section{Model architecture and transport-specific planners}\label{sec:sm_arch}

Both branches share a 2,625-parameter fully convolutional backbone, with input pooling and output interpolation adapted to each branch.
The AOD branch uses exact one-dimensional dynamic programming to plan line-wise moves.
The SLM branch uses a sparse assignment decoder and verifies continuous clearance along 2D trajectories.

\begin{figure*}[htbp]
    \centering
    \includegraphics[width=0.85\linewidth]{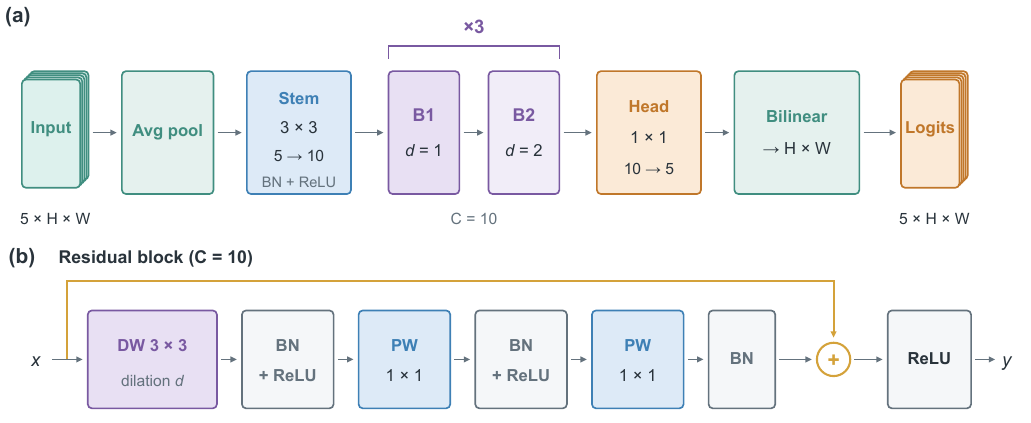}
    \caption{\textbf{Convolutional backbone for rearrangement.}
    \textbf{(a)} The five spatial input maps pass through average pooling, a $3\times3$ convolutional stem and six depthwise-separable residual blocks ($C=10$) with alternating dilations $d=1,2$.
    A $1\times1$ head outputs five coarse-grid logits (stay, left, right, up, and down), which are bilinearly interpolated back to the $H\times W$ lattice.
    \textbf{(b)} Each residual block contains a dilated $3\times3$ depthwise convolution (DW) and two $1\times1$ pointwise convolutions (PW).
    Batch normalization (BN) and ReLU are applied after the first two convolutions.}
    \label{fig:Detailed_Architecture}
\end{figure*}

\subsection{Shared input representation and CNN backbone}

On an $H\times W$ initial array with binary occupation $O$ and target map $T$, the network input is a $5\times H\times W$ tensor
\begin{equation}
    x=\{O,\;T,\;O T,\;T(1-O),\;O(1-T)\},
    \label{eq:sm_input}
\end{equation}
where $OT$, $T(1-O)$, and $O(1-T)$ encode occupied target sites (overlap), empty target sites (deficit), and reservoir atoms outside the target (surplus), respectively.
For AOD transport, $T$ is a binary mask on the initial array.
For SLM transport with a different target spacing, each target point is encoded by bilinearly distributing its weight over the four surrounding source sites.
Before passing $x$ to the network, we apply $s\times s$ average pooling in ceiling mode ($s=8$ for AOD and $s=2$ for SLM) to obtain a coarse grid of size $\lceil H/s\rceil\times \lceil W/s\rceil$.

The backbone in Fig.~\ref{fig:Detailed_Architecture} keeps the coarse-grid resolution throughout.
A $3\times3$ convolutional stem maps the five input channels to hidden width $C=10$ and feeds into six depthwise-separable residual blocks with alternating dilations $d=(1,2,1,2,1,2)$.
Each block has a dilated $3\times3$ depthwise convolution and two $1\times1$ pointwise convolutions.
The first two convolutional layers each use batch normalization followed by ReLU.
The third uses batch normalization, adds an identity skip connection, and then applies a final ReLU.
An output head produces five logits per coarse site for stay, left, right, up, and down.
The parameter count of each module is summarized in Table~\ref{tab:sm_params}.

\begin{table}[b]
\caption{Parameters of the convolutional backbone.}
\label{tab:sm_params}
\begin{ruledtabular}
\begin{tabular}{lcc}
Module & Number & Parameters \\
\hline
Stem & 1 & $470$ \\
Depthwise-separable residual block & 6 & $6\times350$ \\
Output head & 1 & $55$ \\
\hline
Total & -- & $2625$ \\
\end{tabular}
\end{ruledtabular}
\end{table}

\subsection{AOD line-wise DP planner}

At each step, the AOD planner selects one row or column operation by scoring each candidate line action as
\begin{equation}
    S = \lambda_c S_c + \lambda_p S_p + \lambda_n S_n.
    \label{eq:sm_score}
\end{equation}
Here $\lambda_c=64$, $\lambda_p=2$, and $\lambda_n=1$ are weights. $S_c$ is the immediate target-coverage gain, $S_p$ is the potential gain from a cached Manhattan-distance field to unfilled target sites, and $S_n$ sums the per-atom neural move score $s_n(i,a)$ over the displaced atoms on the line:
\begin{equation}
    s_n(i,a)=\frac{L}{4\max(H,W)}\operatorname{clip}\!\left(f_\theta(x)_{i,a}-f_\theta(x)_{i,\mathrm{stay}},-4,4\right),
\end{equation}
where $f_\theta(x)_{i,a}$ is the bilinearly interpolated logit for action $a$ at site $i$, and $L=256$ sets the bound on the total neural contribution of any line action.
The clip function is defined as $\operatorname{clip}(z,z_1,z_2)=\min(\max(z,z_1),z_2)$.

For each row and column with occupied positions $p_1<p_2<\cdots<p_k$, an exact one-dimensional dynamic program chooses displacements $d_i\in\{-1,0,+1\}$ that maximize Eq.~\eqref{eq:sm_score} while preserving strict ordering ($p_i+d_i<p_{i+1}+d_{i+1}$).
A large negative penalty excludes moves outside the lattice.
Together, these constraints prevent boundary violations, collisions, and crossings while allowing simultaneous shifts of adjacent atoms.
The planner scores all rows and columns in one batch and reconstructs optimal displacement vectors for the top 12 candidate lines.
It then applies the first valid nontrivial move that does not revisit a stored board state, updating only the selected line.

We use a threshold $r=\max(4,\lceil N_{\mathrm{target}}/320\rceil)$ to control CNN evaluation and residual repair.
If the initial configuration has at most $4r$ target holes, the planner skips CNN evaluation.
Otherwise, it evaluates the coarse neural field once on the initial board and reuses it throughout the trajectory.
The planner refreshes the hole-distance field every 32 search operations.
If the top-12 shortlist gives no valid unvisited move, it refreshes the distance field, searches all lines with heuristic scores alone, and keeps heuristic-only guidance for the rest of the run.
It also disables neural guidance and refreshes the distance field after $\max(8,H,W)$ search operations without a new maximum target coverage.
When at most $r$ target holes remain, or as a bounded fallback when the search stalls, a deterministic repair routine moves surplus atoms into empty target sites before line search.
Planning stops when all target sites are occupied, no valid action is found, or the step budget is reached.

\subsection{SLM sparse planner and continuous clearance check}

For each target site $\bm t$, the SLM planner considers occupied sources $\bm o$ within $2.25$ times the initial array spacing and retains at most five source--target edges with the lowest neural rank costs.
After sorting the retained edges by physical distance, the planner progressively increases the distance cutoff.
At each cutoff, an augmenting-path search tests whether every target can be matched, subject to a bound on the number of edge visits.
Once it finds a feasible cutoff, an auction algorithm with Euclidean edge costs builds a one-to-one assignment within that cutoff.
If matching is incomplete or fails the clearance check, the planner steps through three fallbacks in order: retrying with all geometric edges within radius 2.25, auction matching at radii 3 and 4, and exact sparse squared-distance matching within radius 5.
Each stage applies the same clearance criterion.

For any two assigned straight-line trajectories, we define $\bm a=\bm o_i-\bm o_j$ and $\bm b=(\bm t_i-\bm o_i)-(\bm t_j-\bm o_j)$ so that their relative separation is $\bm r_i(\eta)-\bm r_j(\eta)=\bm a+\eta\bm b$.
Their closest approach over $\eta\in[0,1]$ occurs at
\begin{equation}
    \eta^*=
    \begin{cases}
    \operatorname{clip}(-\bm a\cdot\bm b/\|\bm b\|^2,0,1) &\bm b\ne \bm 0\\
    0&\bm b=\bm0.
    \end{cases}
\end{equation}
Without time discretization, the verifier enforces $\|\bm a+\eta^*\bm b\|\ge 0.7$ for all potentially close pairs and uses the exact lower bound $\|\bm o_i-\bm o_j\|-\|\bm t_i-\bm o_i\|-\|\bm t_j-\bm o_j\|$ to skip distant pairs.
It also checks that every target receives exactly one occupied source and that no source atom is reused.

\section{Training procedures and benchmark protocols}\label{sec:sm_train}

\subsection{Training on BFS-generated data}

We initialize the shared checkpoint on exact BFS trajectories for $7\times7$ boards, divided into 1,320 for training, 162 for validation, and 167 for testing.
All square-lattice symmetry equivalents remain in the same split.
Each line-wise BFS action gives a dense per-site label on occupied sites from the five classes (stay, left, right, up, down), while empty sites do not contribute to the loss.
Training samples are augmented by all eight $D_4$ symmetries of the square lattice. For these $7\times7$ arrays, the CNN acts directly on the full lattice without spatial pooling.

We train the network on BFS-generated data by minimizing a weighted cross-entropy cost with a smoothed target distribution over the occupied sites $\Omega$:
\begin{equation}
    c_{\rm BFS}
    =
    -\frac{\sum_{(i,j)\in\Omega}\sum_a w_a q_{ij,a}\log p_{ij,a}}
    {\sum_{(i,j)\in\Omega}w_{y_{ij}}},
    \label{eq:sm_loss}
\end{equation}
where $y_{ij}$ is the target class, $p_{ij,a}$ is the predicted softmax probability for class $a$, and $q_{ij,a}=(1-\epsilon)\delta_{a,y_{ij}}+\epsilon/5$ with $\epsilon=0.02$.
To balance staying against moving, we compute inverse-square-root class weights $w_a$ after averaging the counts of the four directional classes.
We train for 120 epochs using AdamW (weight decay $0.01$, batch size 128), a one-cycle learning-rate schedule peaking at $2\times10^{-3}$, and gradient-norm clipping at $1$.
Throughout training, we keep an exponential moving average of the weights (decay $0.999$) and select the averaged checkpoint with the lowest validation loss.

\subsection{Fine-tuning}

\textit{AOD-based rearrangement.} Starting from the BFS-initialized weights, all 2,625 network parameters are adapted to $8\times8$ pooling while keeping the batch-normalization statistics fixed.
This adaptation is performed in two stages, using arrays with $d=100$ and $150$.
Both stages use uniform and Gaussian initial configurations with $90\%$ of the sites occupied, together with central square targets of side length $\lfloor2d/3\rfloor$.
In the first stage, we build a reference inward field across 128 arrays from directional differences of the signed distance to the target boundary.
We fit the coarse-grid directional outputs relative to staying (rescaled by $1/4$) to this pooled reference field with a smooth-$L_1$ loss.
Optimization uses Adam with learning rate $10^{-3}$, batch size 8, and gradient clipping at norm 10.
Testing full rearrangement trajectories on 20 validation arrays, we select the weights after 200 updates of a 1,600-update run.
In the second stage, we refine the 55 parameters of the final output layer to minimize the line-operation count directly.
Because this count is non-differentiable, we optimize it with a derivative-free cross-entropy method across 40 training and 40 validation arrays.
Each of the 40 iterations evaluates 24 random symmetric perturbations, the current mean, and the best prior candidate.
Then it updates the Gaussian search distribution from the six lowest-step solutions.
The final selection on 200 validation arrays chooses the output weights in iteration 29.

\textit{SLM-based rearrangement.} Starting from the same BFS-initialized weights, we fine-tune all $2{,}625$ parameters using $2\times2$ pooling while keeping the batch-normalization statistics fixed.
The training set contains $288$ layouts, evenly divided between the uniform and Gaussian loading distributions.
Each layout has $90\%$ site occupancy and a centered target with a spacing of $1.25$ in units of the initial array spacing.
It includes 96 layouts of size $100\to66$, 64 of size $127\to101$, and 128 of size $150\to100$, sampled with probabilities 0.25, 0.15, and 0.60, respectively.
Within radius 5, we compute reference assignments that satisfy the 0.70 continuous clearance bound.
The Euclidean decoder solves 256 layouts, while exact sparse squared-cost matching handles the remaining 32 Gaussian $127\to101$ layouts.
For each sampled target, its reference source must be among the $42$ source positions closest to the target; otherwise, the target is discarded.
For each remaining target site $\bm t$, we train the network to identify the assigned source among the occupied sites in this neighborhood using the score 
$-1.5\|\bm t -\bm o\|^2+f_0(\bm o)+\bm v(\bm o)\cdot(\bm t -\bm o)$ which is the negative of the cost function in the main text, with fine-tuned parameters.
Cross-entropy minimization runs for 750 AdamW updates on up to 1,024 targets per layout with learning rate $3\times10^{-4}$, weight decay $0.001$, and gradient clipping at norm 2.0.
All network weights and planner settings for both branches are frozen prior to evaluation.

\subsection{AOD benchmark protocol}

We compare our planner against four baselines under the unit-displacement line rule: HM, Tetris, BFS, and DFS.
HM converts Manhattan-distance assignments into unit line operations.
Tetris expands row construction and column compression into unit steps while keeping surplus atoms~\cite{wang2023accelerating}.
Gaussian loading samples sites without replacement with weights centered at $(d-1)/2$ and standard deviation $0.28d$.
We run the methods in cyclically interleaved order on a pinned Intel Xeon Platinum 8488C core, and every measured runtime covers the complete in-memory planning call.
In the scaling tests, we take the median of three repetitions per case.
Both loading distributions carry equal weight, and 95\% intervals use 5,000 stratified bootstrap resamples.

For Figs.~\ref{fig:efficiency} and~\ref{fig:Generalization}, we pair 100 uniform 18-atom $5\times5$ boards with four nine-site targets on rows 1--3 (indices $0,\ldots,4$).
These targets are a square on columns 1--3 and three triangles with row widths 1, 3, and 5 (centered, left-, and right-aligned).
In these tests, DFS is capped at 200 operations, 100,000 parent records, and 10 s.
For Fig.~\ref{fig:benchmark_runtime}, the $d=10$--150 scaling set uses budgets of 120 s and $8d^2$ operations.
The $d=5$--10 insets run on a separate pinned core, with BFS capped at 120 s and 2 GiB.

\subsection{SLM benchmark protocol}

We evaluate six source sizes ($d=30$, 50, 75, 100, 125, and 150) with centered square targets of side $\lfloor2d/3\rfloor$ and spacing 1.25 in units of the initial array spacing.
Each array contains $\lfloor0.9d^2\rfloor$ atoms sampled without replacement, either uniformly or with the same $0.28d$ Gaussian weights used in the AOD tests.
The test set includes 20 layouts per distribution for $d\le 125$ and 128 per distribution at $d=150$.
On the first 64 layouts per distribution at $d=150$, we compute a global rectangular assignment on the dense squared-Euclidean cost matrix using SciPy's linear-assignment solver.
Every baseline assignment is then verified with the same continuous clearance checker.
For each of these layouts, we record the longest and mean displacements over all $10{,}000$ assigned atoms.
In Fig.~\ref{fig:slm_results}, every layout contributes equally to the plotted distributions, which include both loading types.

For timing measurements, our planner executes CNN inference and candidate ranking via a CUDA Graph on an RTX 4090 GPU.
Assignment and clearance checking run on a single pinned Intel Xeon Platinum 8488C core, and the Hungarian baseline uses the same CPU core.
We alternate the method order across layouts, taking the median of three runs per layout for our planner and a single run for the Hungarian baseline.
Measured runtimes cover end-to-end per-layout planning, including GPU transfer and clearance verification.

\AddToHookNext{env/thebibliography/begin}{\interlinepenalty=10000\relax}
\bibliography{AtomRearrangement}

\begin{thebibliography}{22}%
\makeatletter
\providecommand \@ifxundefined [1]{%
 \@ifx{#1\undefined}
}%
\providecommand \@ifnum [1]{%
 \ifnum #1\expandafter \@firstoftwo
 \else \expandafter \@secondoftwo
 \fi
}%
\providecommand \@ifx [1]{%
 \ifx #1\expandafter \@firstoftwo
 \else \expandafter \@secondoftwo
 \fi
}%
\providecommand \natexlab [1]{#1}%
\providecommand \enquote  [1]{``#1''}%
\providecommand \bibnamefont  [1]{#1}%
\providecommand \bibfnamefont [1]{#1}%
\providecommand \citenamefont [1]{#1}%
\providecommand \href@noop [0]{\@secondoftwo}%
\providecommand \href [0]{\begingroup \@sanitize@url \@href}%
\providecommand \@href[1]{\@@startlink{#1}\@@href}%
\providecommand \@@href[1]{\endgroup#1\@@endlink}%
\providecommand \@sanitize@url [0]{\catcode `\\12\catcode `\$12\catcode `\&12\catcode `\#12\catcode `\^12\catcode `\_12\catcode `\%12\relax}%
\providecommand \@@startlink[1]{}%
\providecommand \@@endlink[0]{}%
\providecommand \url  [0]{\begingroup\@sanitize@url \@url }%
\providecommand \@url [1]{\endgroup\@href {#1}{\urlprefix }}%
\providecommand \urlprefix  [0]{URL }%
\providecommand \Eprint [0]{\href }%
\providecommand \doibase [0]{https://doi.org/}%
\providecommand \selectlanguage [0]{\@gobble}%
\providecommand \bibinfo  [0]{\@secondoftwo}%
\providecommand \bibfield  [0]{\@secondoftwo}%
\providecommand \translation [1]{[#1]}%
\providecommand \BibitemOpen [0]{}%
\providecommand \bibitemStop [0]{}%
\providecommand \bibitemNoStop [0]{.\EOS\space}%
\providecommand \EOS [0]{\spacefactor3000\relax}%
\providecommand \BibitemShut  [1]{\csname bibitem#1\endcsname}%
\let\auto@bib@innerbib\@empty
\bibitem [{\citenamefont {Browaeys}\ and\ \citenamefont {Lahaye}(2020)}]{browaeys2020many}%
  \BibitemOpen
  \bibfield  {author} {\bibinfo {author} {\bibfnamefont {A.}~\bibnamefont {Browaeys}}\ and\ \bibinfo {author} {\bibfnamefont {T.}~\bibnamefont {Lahaye}},\ }\bibfield  {title} {\bibinfo {title} {Many-body physics with individually controlled {Rydberg} atoms},\ }\href {https://doi.org/10.1038/s41567-019-0733-z} {\bibfield  {journal} {\bibinfo  {journal} {Nature Physics}\ }\textbf {\bibinfo {volume} {16}},\ \bibinfo {pages} {132} (\bibinfo {year} {2020})}\BibitemShut {NoStop}%
\bibitem [{\citenamefont {Kaufman}\ and\ \citenamefont {Ni}(2021)}]{kaufman2021quantum}%
  \BibitemOpen
  \bibfield  {author} {\bibinfo {author} {\bibfnamefont {A.~M.}\ \bibnamefont {Kaufman}}\ and\ \bibinfo {author} {\bibfnamefont {K.-K.}\ \bibnamefont {Ni}},\ }\bibfield  {title} {\bibinfo {title} {Quantum science with optical tweezer arrays of ultracold atoms and molecules},\ }\href {https://doi.org/10.1038/s41567-021-01357-2} {\bibfield  {journal} {\bibinfo  {journal} {Nature Physics}\ }\textbf {\bibinfo {volume} {17}},\ \bibinfo {pages} {1324} (\bibinfo {year} {2021})}\BibitemShut {NoStop}%
\bibitem [{\citenamefont {Gross}\ and\ \citenamefont {Bloch}(2017)}]{gross2017quantum}%
  \BibitemOpen
  \bibfield  {author} {\bibinfo {author} {\bibfnamefont {C.}~\bibnamefont {Gross}}\ and\ \bibinfo {author} {\bibfnamefont {I.}~\bibnamefont {Bloch}},\ }\bibfield  {title} {\bibinfo {title} {Quantum simulations with ultracold atoms in optical lattices},\ }\href {https://doi.org/10.1126/science.aal3837} {\bibfield  {journal} {\bibinfo  {journal} {Science}\ }\textbf {\bibinfo {volume} {357}},\ \bibinfo {pages} {995} (\bibinfo {year} {2017})}\BibitemShut {NoStop}%
\bibitem [{\citenamefont {Manetsch}\ \emph {et~al.}(2025)\citenamefont {Manetsch}, \citenamefont {Nomura}, \citenamefont {Bataille}, \citenamefont {Lv}, \citenamefont {Leung},\ and\ \citenamefont {Endres}}]{Manetsch2025}%
  \BibitemOpen
  \bibfield  {author} {\bibinfo {author} {\bibfnamefont {H.~J.}\ \bibnamefont {Manetsch}}, \bibinfo {author} {\bibfnamefont {G.}~\bibnamefont {Nomura}}, \bibinfo {author} {\bibfnamefont {E.}~\bibnamefont {Bataille}}, \bibinfo {author} {\bibfnamefont {X.}~\bibnamefont {Lv}}, \bibinfo {author} {\bibfnamefont {K.~H.}\ \bibnamefont {Leung}},\ and\ \bibinfo {author} {\bibfnamefont {M.}~\bibnamefont {Endres}},\ }\bibfield  {title} {\bibinfo {title} {A tweezer array with 6,100 highly coherent atomic qubits},\ }\href {https://doi.org/10.1038/s41586-025-09641-4} {\bibfield  {journal} {\bibinfo  {journal} {Nature}\ }\textbf {\bibinfo {volume} {647}},\ \bibinfo {pages} {60} (\bibinfo {year} {2025})}\BibitemShut {NoStop}%
\bibitem [{\citenamefont {Wang}\ \emph {et~al.}(2026)\citenamefont {Wang}, \citenamefont {Zhang}, \citenamefont {Zhang}, \citenamefont {Liao}, \citenamefont {Wang}, \citenamefont {Tian}, \citenamefont {Ji}, \citenamefont {Wu}, \citenamefont {Ma}, \citenamefont {Qing} \emph {et~al.}}]{wang2026trapping}%
  \BibitemOpen
  \bibfield  {author} {\bibinfo {author} {\bibfnamefont {Y.}~\bibnamefont {Wang}}, \bibinfo {author} {\bibfnamefont {Z.}~\bibnamefont {Zhang}}, \bibinfo {author} {\bibfnamefont {T.}~\bibnamefont {Zhang}}, \bibinfo {author} {\bibfnamefont {Y.}~\bibnamefont {Liao}}, \bibinfo {author} {\bibfnamefont {H.}~\bibnamefont {Wang}}, \bibinfo {author} {\bibfnamefont {Y.}~\bibnamefont {Tian}}, \bibinfo {author} {\bibfnamefont {B.}~\bibnamefont {Ji}}, \bibinfo {author} {\bibfnamefont {Y.}~\bibnamefont {Wu}}, \bibinfo {author} {\bibfnamefont {L.}~\bibnamefont {Ma}}, \bibinfo {author} {\bibfnamefont {C.}~\bibnamefont {Qing}}, \emph {et~al.},\ }\href@noop {} {\bibinfo {title} {Trapping 11,000 atoms in a tweezer array generated by a single metasurface}} (\bibinfo {year} {2026}),\ \Eprint {https://arxiv.org/abs/2606.02715} {arXiv:2606.02715} \BibitemShut {NoStop}%
\bibitem [{\citenamefont {Cain}\ \emph {et~al.}(2026)\citenamefont {Cain}, \citenamefont {Xu}, \citenamefont {King}, \citenamefont {Picard}, \citenamefont {Levine}, \citenamefont {Endres}, \citenamefont {Preskill}, \citenamefont {Huang},\ and\ \citenamefont {Bluvstein}}]{Cain2026}%
  \BibitemOpen
  \bibfield  {author} {\bibinfo {author} {\bibfnamefont {M.}~\bibnamefont {Cain}}, \bibinfo {author} {\bibfnamefont {Q.}~\bibnamefont {Xu}}, \bibinfo {author} {\bibfnamefont {R.}~\bibnamefont {King}}, \bibinfo {author} {\bibfnamefont {L.~R.~B.}\ \bibnamefont {Picard}}, \bibinfo {author} {\bibfnamefont {H.}~\bibnamefont {Levine}}, \bibinfo {author} {\bibfnamefont {M.}~\bibnamefont {Endres}}, \bibinfo {author} {\bibfnamefont {J.}~\bibnamefont {Preskill}}, \bibinfo {author} {\bibfnamefont {H.-Y.}\ \bibnamefont {Huang}},\ and\ \bibinfo {author} {\bibfnamefont {D.}~\bibnamefont {Bluvstein}},\ }\href@noop {} {\bibinfo {title} {Shor's algorithm is possible with as few as 10,000 reconfigurable atomic qubits}} (\bibinfo {year} {2026}),\ \Eprint {https://arxiv.org/abs/2603.28627} {arXiv:2603.28627} \BibitemShut {NoStop}%
\bibitem [{\citenamefont {Barredo}\ \emph {et~al.}(2016)\citenamefont {Barredo}, \citenamefont {de~L{\'e}s{\'e}leuc}, \citenamefont {Lienhard}, \citenamefont {Lahaye},\ and\ \citenamefont {Browaeys}}]{barredo2016atom}%
  \BibitemOpen
  \bibfield  {author} {\bibinfo {author} {\bibfnamefont {D.}~\bibnamefont {Barredo}}, \bibinfo {author} {\bibfnamefont {S.}~\bibnamefont {de~L{\'e}s{\'e}leuc}}, \bibinfo {author} {\bibfnamefont {V.}~\bibnamefont {Lienhard}}, \bibinfo {author} {\bibfnamefont {T.}~\bibnamefont {Lahaye}},\ and\ \bibinfo {author} {\bibfnamefont {A.}~\bibnamefont {Browaeys}},\ }\bibfield  {title} {\bibinfo {title} {An atom-by-atom assembler of defect-free arbitrary two-dimensional atomic arrays},\ }\href {https://doi.org/10.1126/science.aah3778} {\bibfield  {journal} {\bibinfo  {journal} {Science}\ }\textbf {\bibinfo {volume} {354}},\ \bibinfo {pages} {1021} (\bibinfo {year} {2016})}\BibitemShut {NoStop}%
\bibitem [{\citenamefont {Endres}\ \emph {et~al.}(2016)\citenamefont {Endres}, \citenamefont {Bernien}, \citenamefont {Keesling}, \citenamefont {Levine}, \citenamefont {Anschuetz}, \citenamefont {Krajenbrink}, \citenamefont {Senko}, \citenamefont {Vuleti{\'c}}, \citenamefont {Greiner},\ and\ \citenamefont {Lukin}}]{endres2016atom}%
  \BibitemOpen
  \bibfield  {author} {\bibinfo {author} {\bibfnamefont {M.}~\bibnamefont {Endres}}, \bibinfo {author} {\bibfnamefont {H.}~\bibnamefont {Bernien}}, \bibinfo {author} {\bibfnamefont {A.}~\bibnamefont {Keesling}}, \bibinfo {author} {\bibfnamefont {H.}~\bibnamefont {Levine}}, \bibinfo {author} {\bibfnamefont {E.~R.}\ \bibnamefont {Anschuetz}}, \bibinfo {author} {\bibfnamefont {A.}~\bibnamefont {Krajenbrink}}, \bibinfo {author} {\bibfnamefont {C.}~\bibnamefont {Senko}}, \bibinfo {author} {\bibfnamefont {V.}~\bibnamefont {Vuleti{\'c}}}, \bibinfo {author} {\bibfnamefont {M.}~\bibnamefont {Greiner}},\ and\ \bibinfo {author} {\bibfnamefont {M.~D.}\ \bibnamefont {Lukin}},\ }\bibfield  {title} {\bibinfo {title} {Atom-by-atom assembly of defect-free one-dimensional cold atom arrays},\ }\href {https://doi.org/10.1126/science.aah3752} {\bibfield  {journal} {\bibinfo  {journal} {Science}\ }\textbf {\bibinfo {volume} {354}},\ \bibinfo {pages} {1024} (\bibinfo {year} {2016})}\BibitemShut {NoStop}%
\bibitem [{\citenamefont {Lee}\ \emph {et~al.}(2017)\citenamefont {Lee}, \citenamefont {Kim},\ and\ \citenamefont {Ahn}}]{lee2017defect}%
  \BibitemOpen
  \bibfield  {author} {\bibinfo {author} {\bibfnamefont {W.}~\bibnamefont {Lee}}, \bibinfo {author} {\bibfnamefont {H.}~\bibnamefont {Kim}},\ and\ \bibinfo {author} {\bibfnamefont {J.}~\bibnamefont {Ahn}},\ }\bibfield  {title} {\bibinfo {title} {Defect-free atomic array formation using the {Hungarian} matching algorithm},\ }\href {https://doi.org/10.1103/PhysRevA.95.053424} {\bibfield  {journal} {\bibinfo  {journal} {Physical Review A}\ }\textbf {\bibinfo {volume} {95}},\ \bibinfo {pages} {053424} (\bibinfo {year} {2017})}\BibitemShut {NoStop}%
\bibitem [{\citenamefont {Kim}\ \emph {et~al.}(2019)\citenamefont {Kim}, \citenamefont {Kim}, \citenamefont {Lee},\ and\ \citenamefont {Ahn}}]{kim2019gerchberg}%
  \BibitemOpen
  \bibfield  {author} {\bibinfo {author} {\bibfnamefont {H.}~\bibnamefont {Kim}}, \bibinfo {author} {\bibfnamefont {M.}~\bibnamefont {Kim}}, \bibinfo {author} {\bibfnamefont {W.}~\bibnamefont {Lee}},\ and\ \bibinfo {author} {\bibfnamefont {J.}~\bibnamefont {Ahn}},\ }\bibfield  {title} {\bibinfo {title} {{Gerchberg-Saxton} algorithm for fast and efficient atom rearrangement in optical tweezer traps},\ }\href {https://doi.org/10.1364/OE.27.002184} {\bibfield  {journal} {\bibinfo  {journal} {Optics Express}\ }\textbf {\bibinfo {volume} {27}},\ \bibinfo {pages} {2184} (\bibinfo {year} {2019})}\BibitemShut {NoStop}%
\bibitem [{\citenamefont {Schymik}\ \emph {et~al.}(2020)\citenamefont {Schymik}, \citenamefont {Lienhard}, \citenamefont {Barredo}, \citenamefont {Scholl}, \citenamefont {Williams}, \citenamefont {Browaeys},\ and\ \citenamefont {Lahaye}}]{schymik2020enhanced}%
  \BibitemOpen
  \bibfield  {author} {\bibinfo {author} {\bibfnamefont {K.-N.}\ \bibnamefont {Schymik}}, \bibinfo {author} {\bibfnamefont {V.}~\bibnamefont {Lienhard}}, \bibinfo {author} {\bibfnamefont {D.}~\bibnamefont {Barredo}}, \bibinfo {author} {\bibfnamefont {P.}~\bibnamefont {Scholl}}, \bibinfo {author} {\bibfnamefont {H.}~\bibnamefont {Williams}}, \bibinfo {author} {\bibfnamefont {A.}~\bibnamefont {Browaeys}},\ and\ \bibinfo {author} {\bibfnamefont {T.}~\bibnamefont {Lahaye}},\ }\bibfield  {title} {\bibinfo {title} {Enhanced atom-by-atom assembly of arbitrary tweezer arrays},\ }\href {https://doi.org/10.1103/PhysRevA.102.063107} {\bibfield  {journal} {\bibinfo  {journal} {Physical Review A}\ }\textbf {\bibinfo {volume} {102}},\ \bibinfo {pages} {063107} (\bibinfo {year} {2020})}\BibitemShut {NoStop}%
\bibitem [{\citenamefont {Sheng}\ \emph {et~al.}(2021)\citenamefont {Sheng}, \citenamefont {Hou}, \citenamefont {He}, \citenamefont {Xu}, \citenamefont {Wang}, \citenamefont {Zhuang}, \citenamefont {Li}, \citenamefont {Liu}, \citenamefont {Wang},\ and\ \citenamefont {Zhan}}]{sheng2021efficient}%
  \BibitemOpen
  \bibfield  {author} {\bibinfo {author} {\bibfnamefont {C.}~\bibnamefont {Sheng}}, \bibinfo {author} {\bibfnamefont {J.}~\bibnamefont {Hou}}, \bibinfo {author} {\bibfnamefont {X.}~\bibnamefont {He}}, \bibinfo {author} {\bibfnamefont {P.}~\bibnamefont {Xu}}, \bibinfo {author} {\bibfnamefont {K.}~\bibnamefont {Wang}}, \bibinfo {author} {\bibfnamefont {J.}~\bibnamefont {Zhuang}}, \bibinfo {author} {\bibfnamefont {X.}~\bibnamefont {Li}}, \bibinfo {author} {\bibfnamefont {M.}~\bibnamefont {Liu}}, \bibinfo {author} {\bibfnamefont {J.}~\bibnamefont {Wang}},\ and\ \bibinfo {author} {\bibfnamefont {M.}~\bibnamefont {Zhan}},\ }\bibfield  {title} {\bibinfo {title} {Efficient preparation of two-dimensional defect-free atom arrays with near-fewest sorting-atom moves},\ }\href {https://doi.org/10.1103/PhysRevResearch.3.023008} {\bibfield  {journal} {\bibinfo  {journal} {Physical Review Research}\ }\textbf {\bibinfo {volume} {3}},\ \bibinfo {pages} {023008} (\bibinfo {year} {2021})}\BibitemShut {NoStop}%
\bibitem [{\citenamefont {Tian}\ \emph {et~al.}(2023)\citenamefont {Tian}, \citenamefont {Wee}, \citenamefont {Qu}, \citenamefont {Lim}, \citenamefont {Datla}, \citenamefont {Koh},\ and\ \citenamefont {Loh}}]{tian2023parallel}%
  \BibitemOpen
  \bibfield  {author} {\bibinfo {author} {\bibfnamefont {W.}~\bibnamefont {Tian}}, \bibinfo {author} {\bibfnamefont {W.~J.}\ \bibnamefont {Wee}}, \bibinfo {author} {\bibfnamefont {A.}~\bibnamefont {Qu}}, \bibinfo {author} {\bibfnamefont {B.~J.~M.}\ \bibnamefont {Lim}}, \bibinfo {author} {\bibfnamefont {P.~R.}\ \bibnamefont {Datla}}, \bibinfo {author} {\bibfnamefont {V.~P.~W.}\ \bibnamefont {Koh}},\ and\ \bibinfo {author} {\bibfnamefont {H.}~\bibnamefont {Loh}},\ }\bibfield  {title} {\bibinfo {title} {Parallel assembly of arbitrary defect-free atom arrays with a multitweezer algorithm},\ }\href {https://doi.org/10.1103/PhysRevApplied.19.034048} {\bibfield  {journal} {\bibinfo  {journal} {Physical Review Applied}\ }\textbf {\bibinfo {volume} {19}},\ \bibinfo {pages} {034048} (\bibinfo {year} {2023})}\BibitemShut {NoStop}%
\bibitem [{\citenamefont {Wang}\ \emph {et~al.}(2023)\citenamefont {Wang}, \citenamefont {Zhang}, \citenamefont {Zhang}, \citenamefont {Mei}, \citenamefont {Wang}, \citenamefont {Hu},\ and\ \citenamefont {Chen}}]{wang2023accelerating}%
  \BibitemOpen
  \bibfield  {author} {\bibinfo {author} {\bibfnamefont {S.}~\bibnamefont {Wang}}, \bibinfo {author} {\bibfnamefont {W.}~\bibnamefont {Zhang}}, \bibinfo {author} {\bibfnamefont {T.}~\bibnamefont {Zhang}}, \bibinfo {author} {\bibfnamefont {S.}~\bibnamefont {Mei}}, \bibinfo {author} {\bibfnamefont {Y.}~\bibnamefont {Wang}}, \bibinfo {author} {\bibfnamefont {J.}~\bibnamefont {Hu}},\ and\ \bibinfo {author} {\bibfnamefont {W.}~\bibnamefont {Chen}},\ }\bibfield  {title} {\bibinfo {title} {Accelerating the assembly of defect-free atomic arrays with maximum parallelisms},\ }\href {https://doi.org/10.1103/PhysRevApplied.19.054032} {\bibfield  {journal} {\bibinfo  {journal} {Physical Review Applied}\ }\textbf {\bibinfo {volume} {19}},\ \bibinfo {pages} {054032} (\bibinfo {year} {2023})}\BibitemShut {NoStop}%
\bibitem [{\citenamefont {Lin}\ \emph {et~al.}(2025)\citenamefont {Lin}, \citenamefont {Zhong}, \citenamefont {Li}, \citenamefont {Zhao}, \citenamefont {Zheng}, \citenamefont {Hu}, \citenamefont {Wu}, \citenamefont {Wu}, \citenamefont {Ma}, \citenamefont {Gao}, \citenamefont {Zhu}, \citenamefont {Su}, \citenamefont {Ouyang}, \citenamefont {Zhang}, \citenamefont {Rui}, \citenamefont {Chen}, \citenamefont {Lu},\ and\ \citenamefont {Pan}}]{lin2024ai}%
  \BibitemOpen
  \bibfield  {author} {\bibinfo {author} {\bibfnamefont {R.}~\bibnamefont {Lin}}, \bibinfo {author} {\bibfnamefont {H.-S.}\ \bibnamefont {Zhong}}, \bibinfo {author} {\bibfnamefont {Y.}~\bibnamefont {Li}}, \bibinfo {author} {\bibfnamefont {Z.-R.}\ \bibnamefont {Zhao}}, \bibinfo {author} {\bibfnamefont {L.-T.}\ \bibnamefont {Zheng}}, \bibinfo {author} {\bibfnamefont {T.-R.}\ \bibnamefont {Hu}}, \bibinfo {author} {\bibfnamefont {H.-M.}\ \bibnamefont {Wu}}, \bibinfo {author} {\bibfnamefont {Z.}~\bibnamefont {Wu}}, \bibinfo {author} {\bibfnamefont {W.-J.}\ \bibnamefont {Ma}}, \bibinfo {author} {\bibfnamefont {Y.}~\bibnamefont {Gao}}, \bibinfo {author} {\bibfnamefont {Y.-K.}\ \bibnamefont {Zhu}}, \bibinfo {author} {\bibfnamefont {Z.-F.}\ \bibnamefont {Su}}, \bibinfo {author} {\bibfnamefont {W.-L.}\ \bibnamefont {Ouyang}}, \bibinfo {author} {\bibfnamefont {Y.-C.}\ \bibnamefont {Zhang}}, \bibinfo {author} {\bibfnamefont {J.}~\bibnamefont {Rui}}, \bibinfo {author} {\bibfnamefont {M.-C.}\ \bibnamefont {Chen}}, \bibinfo
  {author} {\bibfnamefont {C.-Y.}\ \bibnamefont {Lu}},\ and\ \bibinfo {author} {\bibfnamefont {J.-W.}\ \bibnamefont {Pan}},\ }\bibfield  {title} {\bibinfo {title} {{AI}-enabled parallel assembly of thousands of defect-free neutral atom arrays},\ }\href {https://doi.org/10.1103/2ym8-vs82} {\bibfield  {journal} {\bibinfo  {journal} {Phys. Rev. Lett.}\ }\textbf {\bibinfo {volume} {135}},\ \bibinfo {pages} {060602} (\bibinfo {year} {2025})}\BibitemShut {NoStop}%
\bibitem [{\citenamefont {Knottnerus}\ \emph {et~al.}(2025)\citenamefont {Knottnerus}, \citenamefont {Tseng}, \citenamefont {Urech}, \citenamefont {Spreeuw},\ and\ \citenamefont {Schreck}}]{knottnerus2025slm}%
  \BibitemOpen
  \bibfield  {author} {\bibinfo {author} {\bibfnamefont {I.~H.~A.}\ \bibnamefont {Knottnerus}}, \bibinfo {author} {\bibfnamefont {Y.~C.}\ \bibnamefont {Tseng}}, \bibinfo {author} {\bibfnamefont {A.}~\bibnamefont {Urech}}, \bibinfo {author} {\bibfnamefont {R.~J.~C.}\ \bibnamefont {Spreeuw}},\ and\ \bibinfo {author} {\bibfnamefont {F.}~\bibnamefont {Schreck}},\ }\bibfield  {title} {\bibinfo {title} {Parallel assembly of neutral atom arrays with an {SLM} using linear phase interpolation},\ }\href {https://doi.org/10.21468/SciPostPhys.19.4.118} {\bibfield  {journal} {\bibinfo  {journal} {SciPost Phys.}\ }\textbf {\bibinfo {volume} {19}},\ \bibinfo {pages} {118} (\bibinfo {year} {2025})}\BibitemShut {NoStop}%
\bibitem [{\citenamefont {Engel}\ \emph {et~al.}(2026)\citenamefont {Engel}, \citenamefont {Gong}, \citenamefont {Lin}, \citenamefont {Christakis}, \citenamefont {Ni},\ and\ \citenamefont {Yao}}]{engel2026omnidirectional}%
  \BibitemOpen
  \bibfield  {author} {\bibinfo {author} {\bibfnamefont {S.~A.}\ \bibnamefont {Engel}}, \bibinfo {author} {\bibfnamefont {D.}~\bibnamefont {Gong}}, \bibinfo {author} {\bibfnamefont {Z.}~\bibnamefont {Lin}}, \bibinfo {author} {\bibfnamefont {L.}~\bibnamefont {Christakis}}, \bibinfo {author} {\bibfnamefont {K.-K.}\ \bibnamefont {Ni}},\ and\ \bibinfo {author} {\bibfnamefont {N.~Y.}\ \bibnamefont {Yao}},\ }\href@noop {} {\bibinfo {title} {Parallel omnidirectional atom rearrangement with dynamic holograms}} (\bibinfo {year} {2026}),\ \Eprint {https://arxiv.org/abs/2610.27053} {arXiv:2610.27053} \BibitemShut {NoStop}%
\bibitem [{\citenamefont {Zhang}\ \emph {et~al.}(2026)\citenamefont {Zhang}, \citenamefont {Li}, \citenamefont {Zhai},\ and\ \citenamefont {Chen}}]{zhang2026assembling}%
  \BibitemOpen
  \bibfield  {author} {\bibinfo {author} {\bibfnamefont {T.}~\bibnamefont {Zhang}}, \bibinfo {author} {\bibfnamefont {X.}~\bibnamefont {Li}}, \bibinfo {author} {\bibfnamefont {H.}~\bibnamefont {Zhai}},\ and\ \bibinfo {author} {\bibfnamefont {L.}~\bibnamefont {Chen}},\ }\href@noop {} {\bibinfo {title} {An algorithm for fast assembling large-scale defect-free atom arrays}} (\bibinfo {year} {2026}),\ \Eprint {https://arxiv.org/abs/2604.08669} {arXiv:2604.08669} \BibitemShut {NoStop}%
\bibitem [{\citenamefont {Carleo}\ \emph {et~al.}(2019)\citenamefont {Carleo}, \citenamefont {Cirac}, \citenamefont {Cranmer}, \citenamefont {Daudet}, \citenamefont {Schuld}, \citenamefont {Tishby}, \citenamefont {Vogt-Maranto},\ and\ \citenamefont {Zdeborov{\'a}}}]{carleo2019physical}%
  \BibitemOpen
  \bibfield  {author} {\bibinfo {author} {\bibfnamefont {G.}~\bibnamefont {Carleo}}, \bibinfo {author} {\bibfnamefont {I.}~\bibnamefont {Cirac}}, \bibinfo {author} {\bibfnamefont {K.}~\bibnamefont {Cranmer}}, \bibinfo {author} {\bibfnamefont {L.}~\bibnamefont {Daudet}}, \bibinfo {author} {\bibfnamefont {M.}~\bibnamefont {Schuld}}, \bibinfo {author} {\bibfnamefont {N.}~\bibnamefont {Tishby}}, \bibinfo {author} {\bibfnamefont {L.}~\bibnamefont {Vogt-Maranto}},\ and\ \bibinfo {author} {\bibfnamefont {L.}~\bibnamefont {Zdeborov{\'a}}},\ }\bibfield  {title} {\bibinfo {title} {Machine learning and the physical sciences},\ }\href {https://doi.org/10.1103/RevModPhys.91.045002} {\bibfield  {journal} {\bibinfo  {journal} {Reviews of Modern Physics}\ }\textbf {\bibinfo {volume} {91}},\ \bibinfo {pages} {045002} (\bibinfo {year} {2019})}\BibitemShut {NoStop}%
\bibitem [{\citenamefont {Bytyqi}\ \emph {et~al.}(2026)\citenamefont {Bytyqi}, \citenamefont {Sinclair}, \citenamefont {Ramette},\ and\ \citenamefont {Vuleti{\'c}}}]{bytyqi2026device}%
  \BibitemOpen
  \bibfield  {author} {\bibinfo {author} {\bibfnamefont {E.}~\bibnamefont {Bytyqi}}, \bibinfo {author} {\bibfnamefont {J.}~\bibnamefont {Sinclair}}, \bibinfo {author} {\bibfnamefont {J.}~\bibnamefont {Ramette}},\ and\ \bibinfo {author} {\bibfnamefont {V.}~\bibnamefont {Vuleti{\'c}}},\ }\bibfield  {title} {\bibinfo {title} {Device for mhz-rate rastering of arbitrary 2{D} optical potentials},\ }\href {https://doi.org/10.1364/OL.596039} {\bibfield  {journal} {\bibinfo  {journal} {Optics Letters}\ }\textbf {\bibinfo {volume} {51}},\ \bibinfo {pages} {3729} (\bibinfo {year} {2026})}\BibitemShut {NoStop}%
\bibitem [{\citenamefont {Wei}\ \emph {et~al.}(2026)\citenamefont {Wei}, \citenamefont {Li}, \citenamefont {Karve}, \citenamefont {Shaw}, \citenamefont {Schuster},\ and\ \citenamefont {Simon}}]{wei202610}%
  \BibitemOpen
  \bibfield  {author} {\bibinfo {author} {\bibfnamefont {X.}~\bibnamefont {Wei}}, \bibinfo {author} {\bibfnamefont {Z.}~\bibnamefont {Li}}, \bibinfo {author} {\bibfnamefont {A.~V.}\ \bibnamefont {Karve}}, \bibinfo {author} {\bibfnamefont {A.~L.}\ \bibnamefont {Shaw}}, \bibinfo {author} {\bibfnamefont {D.~I.}\ \bibnamefont {Schuster}},\ and\ \bibinfo {author} {\bibfnamefont {J.}~\bibnamefont {Simon}},\ }\href@noop {} {\bibinfo {title} {A 10 megahertz spatial light modulator}} (\bibinfo {year} {2026}),\ \Eprint {https://arxiv.org/abs/2601.08906} {arXiv:2601.08906} \BibitemShut {NoStop}%
\bibitem [{\citenamefont {Deters}\ \emph {et~al.}(2026)\citenamefont {Deters}, \citenamefont {Li}, \citenamefont {Douglas}, \citenamefont {Greiner},\ and\ \citenamefont {Young}}]{deters2026ultrafast}%
  \BibitemOpen
  \bibfield  {author} {\bibinfo {author} {\bibfnamefont {A.~D.}\ \bibnamefont {Deters}}, \bibinfo {author} {\bibfnamefont {Y.}~\bibnamefont {Li}}, \bibinfo {author} {\bibfnamefont {A.}~\bibnamefont {Douglas}}, \bibinfo {author} {\bibfnamefont {M.}~\bibnamefont {Greiner}},\ and\ \bibinfo {author} {\bibfnamefont {A.~W.}\ \bibnamefont {Young}},\ }\href@noop {} {\bibinfo {title} {Ultrafast and high resolution spatial light modulation for cold atoms}} (\bibinfo {year} {2026}),\ \Eprint {https://arxiv.org/abs/2608.18071} {arXiv:2608.18071} \BibitemShut {NoStop}%
\end{thebibliography}%

\end{document}